\pdfoutput=1
\documentclass{seg}
\usepackage[round,authoryear]{natbib}

\title{Acoustic impedance inversion method based on quantum neural networks and tree tensor networks on superconducting quantum computers}

\author{%
  Zhen Liu$^{1,2}$, Xinming Wu$^{1,2}$\thanks{Corresponding author: \href{mailto:xinmwu@ustc.edu.cn}{xinmwu@ustc.edu.cn}. ORCID: \href{https://orcid.org/0000-0002-4910-8253}{0000-0002-4910-8253}.},\\
  Jing Yang$^{1,2}$, Cun Yang$^{1,2,3}$, Shili Pang$^{1,2}$,\\
  Lei Wang$^{4}$, and Jiale Zhou$^{4}$
}
\date{}

\begin{document}

\maketitle

\begin{center}
    \footnotesize
    $^{1}$School of Earth and Space Sciences, University of Science and Technology of China, Hefei, Anhui 230026, China\\
    $^{2}$State Key Laboratory of Precision Geodesy, University of Science and Technology of China, Hefei, Anhui 230026, China\\
    $^{3}$Department of Offshore Petroleum Exploration, PetroChina Hangzhou Research Institute of Geology, Hangzhou 310023, China\\
    $^{4}$China Telecom Quantum Information Technology Group Co., Ltd., Hefei, Anhui 230088, China
\end{center}

\begin{abstract}
Acoustic impedance inversion is limited by band-limited reflections and nonuniqueness: reflection data cannot recover the low-frequency background, whereas seismic-to-impedance mapping is strongly nonlinear and data-intensive. An initial-model-constrained quantum residual inversion framework is developed to address these limitations. A relative-geologic-time (RGT)-constrained 3D model built strictly from training wells supplies the low-frequency background, reducing the learning task to the standardized log-impedance residual. Seventeen principal components of 27 seismic attributes plus one initial-model feature form an 18-dimensional input; a ring-entangled quantum neural network (QNN) and a hierarchical tree tensor network (TTN) re-upload attributes onto six or eight qubits and map Pauli-$Z$ expectations to the residual via affine readout, benchmarked against linear ridge regression, parameter-matched MLPs, and a 1D dilated CNN. Frozen circuits are executed on two superconducting processors, Tianyan-287 and Shishan-002 (11,600 circuits each). On the ideal simulator, QNN and TTN raise SEAM test-trace $R^{2}$ from $0.558$ (initial model) and $0.736$ (ridge) to $0.967$ and $0.948$---tracking a parameter-matched MLP ($0.974$) and CNN ($0.988$) with 1.03\%--4.03\% of the CNN parameter count. Directly decoded six-qubit Teapot Dome hardware runs achieve simulator-referenced $R^{2} = 0.945/0.865$ on Tianyan-287 and $0.958/0.976$ on Shishan-002 ($0.992/0.995$ with readout mitigation), while eight-qubit SEAM TTN on Shishan-002 preserves layered trends ($R^{2} = 0.527$, $r = 0.810$) and reduces ground-truth window RMSE by 57\% relative to the initial model ($1.44$ to $0.62\times10^{6}$~SI). Assigning low-frequency structure to a geological prior enables compact quantum circuits to recover band-limited impedance detail on noisy superconducting hardware.
\end{abstract}
\noindent\textbf{Keywords:} quantum computing, quantum neural network, tree tensor network, acoustic impedance inversion, superconducting quantum computer

\section{Introduction}
Acoustic impedance links seismic reflections to rock properties, yet its inversion is nonlinear, nonunique, and constrained by band-limited data. Reflection seismograms record only impedance contrasts within the seismic band; the missing low-frequency background must be supplied by wells, priors, or geological interpretation \citep{Oldenburg1983}. Learned seismic-to-impedance mappings can fuse high-dimensional attributes efficiently \citep{Das2019,Wu2021}, but larger networks do not remove this dependence on low-frequency prior: an inaccurate initial model shifts the absolute impedance regardless of mapping accuracy. Relative geologic time (RGT) estimated from three-dimensional (3D) seismic data provides an isochronal stratigraphic framework for constructing geologically consistent initial impedance volumes \citep{Dou2026}. The resulting strategy separates low-frequency background, carried by the initial model, from band-limited detail, learned as a residual. This decomposition, however, leaves a challenging high-dimensional nonlinear learning problem: the residual is small in amplitude, sensitive to noise, and must combine amplitude, energy, time-shift, analytic-signal, and multiscale attributes from limited well labels.

This decomposition aligns naturally with near-term noisy intermediate-scale quantum (NISQ) processors \citep{Preskill2018}. Once a geological prior fixes the smooth background, only the band-limited residual needs to be learned, allowing a shallow circuit to focus its limited qubits and coherence on fine impedance detail. Parameterized quantum circuits act as compact nonlinear mappings in Hilbert space \citep{PerezSalinas2020}: data re-uploading repeatedly injects the 18 attributes through rotation gates on six or eight qubits, entangling gates combine attributes into high-order correlations, and the $2^{n}-1$ Pauli-$Z$ product expectations form structured nonlinear features for a simple affine readout. Ring entanglement captures global attribute correlations, whereas a tree tensor network \citep{Grant2018} aggregates information hierarchically---analogous to multiscale stratigraphic layering---with fewer two-qubit gates. However, barren plateaus and hardware noise can limit trainability \citep{McClean2018,Wang2021}, making it essential to match circuit structure to the prior-constrained residual task. Prior geophysical quantum studies have explored quantum-inspired heuristics and quantum-analogy signal processing \citep{Wei2006,Nie2009,Zhang2018,Cheng2022,Xue2025}, quantum annealing and global optimization \citep{Alulaiw2015,Greer2020,Greer2023,Souza2022,Dukalski2023,Wang2024,Vashisth2024,Nguyen2025,Vashisth2026}, and gate-model quantum algorithms for wave simulation, inverse problems, and simulator-based seismic inversion \citep{Moradi2018,Albino2022,Jiang2024,Liu2025,Vashisth2025,Wang2025,Wen2025}. Whether gate-model continuous impedance inversion survives finite shots, readout errors, and decoherence on physical superconducting hardware---and how chip performance and tuning shape the results---remains untested.

\begin{figure}[!htb]
    \centering
    \includegraphics[width=\textwidth]{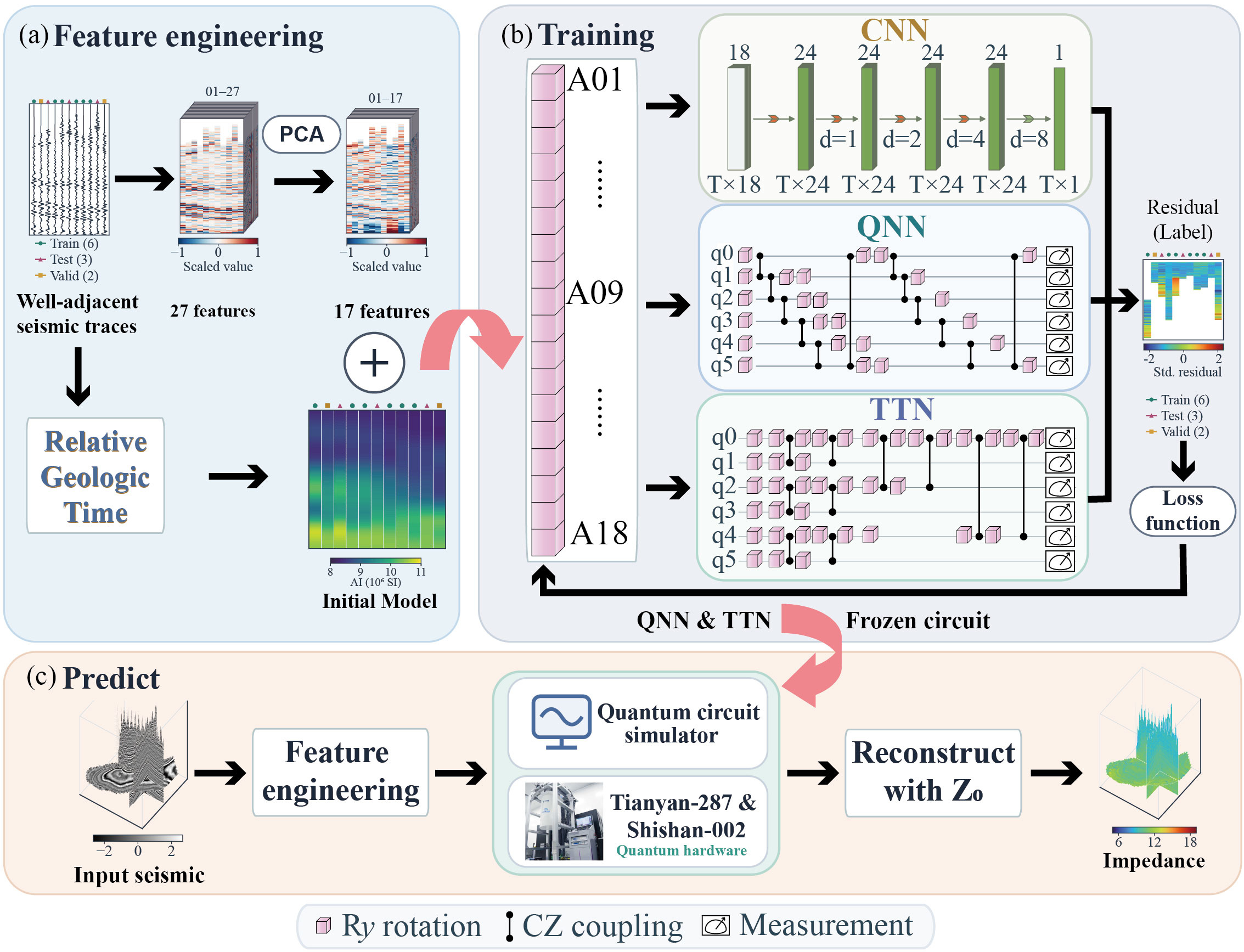}
\caption{Workflow of initial-model-constrained quantum acoustic impedance inversion. (a) Feature engineering: well-adjacent seismic traces yield 27 attributes reduced by PCA to 17 principal components, which combine with the relative-geologic-time (RGT)-derived initial-model feature into an 18-dimensional sample input. (b) CNN, QNN, and TTN architectures; the networks predict standardized log-impedance residuals that are compared with the residual label in the loss function. (c) Frozen encoding, circuit parameters, and affine readout are executed on the ideal simulator or on the Tianyan-287 and Shishan-002 superconducting quantum computers; predicted residuals are combined with the initial model $Z_0$ to reconstruct acoustic impedance.}
\label{fig:workflow}
\end{figure}

The integration of a geological prior with compact quantum residual learning is evaluated on two superconducting quantum computers. An RGT-constrained 3D model provides the low-frequency background; 17 principal components of 27 seismic attributes plus one initial-model feature form the 18-dimensional input; and a ring QNN and a tree TTN are trained to learn only the standardized log-impedance residual, benchmarked against classical models spanning linear ridge regression, parameter-matched MLPs, and a 1D dilated CNN. After training on an ideal state-vector simulator, the encoding, circuit parameters, and affine readout are frozen and executed on Tianyan-287 (105 data qubits) and Shishan-002 (19 qubits) across synthetic SEAM and field Teapot Dome windows. Three questions are investigated: (i) whether compact quantum residual learners capture primary impedance interfaces and layered structure; (ii) whether frozen circuits preserve simulator-consistent predictions under finite-shot, readout, and decoherence noise; and (iii) how coherence, gate and readout fidelities, native coupling topology, and tuning state of the two chips govern cross-platform inversion differences. By separating the contribution of the geological prior from that of the quantum circuit, hardware evidence and design guidelines are established for quantum-assisted geophysical inversion (Figure~\ref{fig:workflow}).

\section{Methods}
\subsection{Input features and residual target}
Following this decomposition, the RGT-constrained 3D initial model supplies the low-frequency background of acoustic impedance (AI, in $\mathrm{kg\cdot m^{-2}\cdot s^{-1}}$, denoted SI) and the quantum circuits learn only the standardized log-impedance residual (Figure~\ref{fig:workflow}). SEAM synthetic seismograms were generated by mapping impedance to time (4-ms sampling), computing reflection coefficients between adjacent samples, and convolving with a 25-Hz zero-phase Ricker wavelet; Teapot Dome uses measured field seismic data. In both datasets the initial impedance model is built in the isochronal stratigraphic framework from RGT-constrained 3D modeling \citep{Dou2026} using strictly training-set wells (and low-weight auxiliary training wells on Teapot Dome), excluding validation and blind-test wells to prevent data leakage. Initial traces are extracted from well-adjacent gathers and aligned with seismic traces and labels on a common time grid.

Each full trace yields 27 attributes covering normalized amplitude, cumulative energy, time-shifted samples, analytic-signal quantities, multiscale Gaussian-smoothed amplitudes and envelopes, a relative impedance proxy, and normalized time (Supplementary Table~S1). After fitting-set standardization, PCA retains 17 principal components (PC1--PC17) explaining 97.88\% and 96.94\% of the variance for SEAM and Teapot Dome (Supplementary Table~S2). Arctangent-compressed PC scores and a tanh-compressed standardized $\ln Z_0$ feature form the 18-dimensional input, with all transforms fixed from the fitting set.

The standardized log-impedance residual is the prediction target, and acoustic impedance is reconstructed as
\begin{equation}
\widehat{Z}=Z_{0}\exp\!\left[\mu_{r}+\sigma_{r}\operatorname{clip}(\widehat{y},-5,5)\right],
\label{eq:imp}
\end{equation}
where $\widehat{y}$ is the predicted standardized residual, $Z_{0}$ is the initial impedance at the same sample, $\mu_{r}$ and $\sigma_{r}$ are the fitting-set mean and standard deviation of $r = \ln(Z_{\mathrm{true}}/Z_{0})$, and $\widehat{y}$ is clipped to $[-5,5]$ before exponentiation.

\subsection{Data partitions}
The SEAM section spans 501 lateral positions over 0--35~km and 600 depth samples at 10-m spacing, mapped to 1,467 time samples at 4-ms sampling; the velocity field was used only for depth-to-time mapping and evaluation coordinates, whereas network input consists solely of the seismic attribute principal components and the initial-model feature. Fifty pseudo-wells were split into 32 fitting, 8 validation, and 10 independent test wells. Teapot Dome data cover 0--1100~ms two-way traveltime at 2-ms sampling; 11 quality-controlled tied wells were partitioned by whole wells into 6 fitting, 2 validation, and 3 fixed blind-test wells from distinct spatial clusters. Samples lacking adequate log, tie, or seismic support were masked, and each fitting well had equal total weight.

\subsection{Quantum circuits and classical readout}
Each sample input $x$ is encoded through rotation gates whose angles are set by fixed input indices and trainable gains and biases \citep{PerezSalinas2020}:
\begin{equation}
\theta_{\ell}(x)=g_{\ell}x_{j(\ell)}+b_{\ell},
\label{eq:angle}
\end{equation}
where $g_{\ell}$ and $b_{\ell}$ are trainable gain and bias, $j(\ell)$ selects the input component, and $x_{j}$ is its value. From the all-zero state, the encoded input evolves as
\begin{equation}
|\psi(x;\Theta)\rangle=U_{L}(x;\Theta_{L})\cdots U_{1}(x;\Theta_{1})|0\rangle^{\otimes n},
\label{eq:state}
\end{equation}
where $x$ is one sample input, $n$ is qubit count, $L$ is the number of ordered operations, $U_{\ell}$ is a gate or gate group, and $\Theta_{\ell}$ collects the trainable encoding parameters; data-dependent rotation angles follow Eq.~\eqref{eq:angle}, and parameter-free CZ gates correlate qubits.

QNN and TTN share input encoding and readout but differ in CZ connectivity and re-uploading order (Figure~\ref{fig:workflow}b). Each QNN repetition applies $R_Y$ rotations on all qubits, CZ gates on nearest-neighbor pairs $(q,(q+1)\bmod n)$ forming a closed ring, and a second $R_Y$ set; SEAM uses $n = 8$, $L = 4$ and Teapot Dome $n = 6$, $L = 2$. The TTN first applies $R_Y$ encoding on all qubits, then repeats $L$ tree stages in which all $n$ qubits are hierarchically paired by $R_Y$--CZ--$R_Y$ operations---six-qubit sequence (0,1), (2,3), (4,5) $\rightarrow$ (0,2) $\rightarrow$ (0,4) and analogously for eight qubits---retaining one qubit per pair at each level before re-activating all qubits for the next stage (Supplementary Section~S2). The ring QNN emphasizes global pairwise correlations, whereas the tree TTN aggregates information hierarchically like multiscale stratigraphic layering with fewer two-qubit gates.

For any nonempty subset $S$ of qubits, the Pauli-$Z$ product expectation is
\begin{equation}
m_{S}(x;\Theta)=\langle\psi(x;\Theta)|\prod_{q\in S}Z_{q}|\psi(x;\Theta)\rangle,
\label{eq:obs}
\end{equation}
where $Z_{q}$ acts on qubit $q$; an $n$-qubit circuit gives $2^{n}-1$ observables (255 for 8 qubits, 63 for 6 qubits), computed exactly from state probabilities on the simulator and estimated from finite-shot bitstrings on hardware, all from one measurement basis \citep{Crawford2021}. The frozen affine readout predicts the standardized residual as
\begin{equation}
\widehat{y}=b_{\mathrm{out}}+\sum_{S\neq\varnothing}w_{S}m_{S},
\label{eq:read}
\end{equation}
where $b_{\mathrm{out}}$ is the intercept, $w_{S}$ is the weight for subset $S$, and $m_{S}$ is its expectation; for $N_{R}$ rotation gates the total parameter count is $P = 2N_{R} + 2^{n}$ (Supplementary Table~S3).

Classical baselines span three capacity regimes sharing identical inputs, residual targets, and splits (Supplementary Table~S3): (i) samplewise linear ridge regression (19 parameters); (ii) a parameter-matched samplewise tanh MLP (381 parameters for SEAM; 121 for Teapot Dome); and (iii) a 1D dilated CNN mapping each trace of $T\times18$ features via four 24-channel dilated layers (kernel 5, dilation 1/2/4/8, Swish activation; \citealp{Ramachandran2017,Yu2016}) and a linear output (61-sample receptive field, 10,921 parameters; Figure~\ref{fig:workflow}b).

\subsection{Training, freezing, and hardware execution}
Quantum circuits were trained on a differentiable state-vector simulator (Figure~\ref{fig:workflow}b, c): ridge regression initialized the affine readout, and Adam jointly updated encoding gains, rotation biases, and readout weights. The loss combines standardized residual, vertical log-impedance gradient, and synthetic seismic-response errors with L2 regularization on readout weights:
\begin{equation}
\mathcal{L}=\mathcal{L}_{\mathrm{data}}+0.6\mathcal{L}_{\nabla\log Z}+3.0\mathcal{L}_{\mathrm{forward}}+\lambda_{w}\|\mathbf{W}\|_{2}^{2},
\label{eq:loss}
\end{equation}
where $\mathcal{L}_{\mathrm{data}}$, $\mathcal{L}_{\nabla\log Z}$, and $\mathcal{L}_{\mathrm{forward}}$ are the residual, vertical log-impedance gradient, and synthetic seismic-response errors (Supplementary Section~S2), $\mathbf{W}$ is the readout-weight vector, and $\lambda_{w} = 0.0002$; gradient and forward-convolution terms are evaluated on contiguous trace segments using the 25-Hz Ricker wavelet. Checkpoints were selected by validation RMSE in physical units; Teapot Dome learning rates (0.007, 0.001, 0.0003) were tested with batch size 512 and up to 160 epochs before freezing all parameters.

On Tianyan-287 \citep{Tianyan2025}, eight-qubit SEAM and six-qubit Teapot Dome circuits were embedded directly into the 2D native CZ graph without SWAP gates, executing 2,600 circuits per SEAM task and 3,200 per Teapot Dome task (11,600 total; $\sim$81~min proportional runtime) at 512 shots per circuit. Shishan-002 received 11,600 circuits over the same windows via OpenQASM2 at 1,024 shots per circuit (logical vs.\ 1D-chain routed CZ counts and depths in Supplementary Table~S3), with six-qubit Teapot Dome circuits mapped to its Q1--Q6 chain; both processors ran identical frozen SEAM checkpoints and separately frozen, identically structured six-qubit Teapot Dome checkpoints, each benchmarked directly against its paired exact simulator (Supplementary Figure~S3 and Table~S5). Counts were decoded directly with the frozen readout (Figure~\ref{fig:workflow}c) on identical cropped windows (Supplementary Figure~S1): SEAM $26\times100$ samples (27.58--29.33~km, 3200--3596~ms; Figure~\ref{fig:seam}i--p) and Teapot Dome $32\times100$ samples on Crossline 95 (inline 241--272, 600--798~ms; Figure~\ref{fig:teapot}e--l).

\section{Results}
\subsection{Ideal-simulator inversion}
\begin{figure}[!htb]
    \centering
    \includegraphics[width=\textwidth]{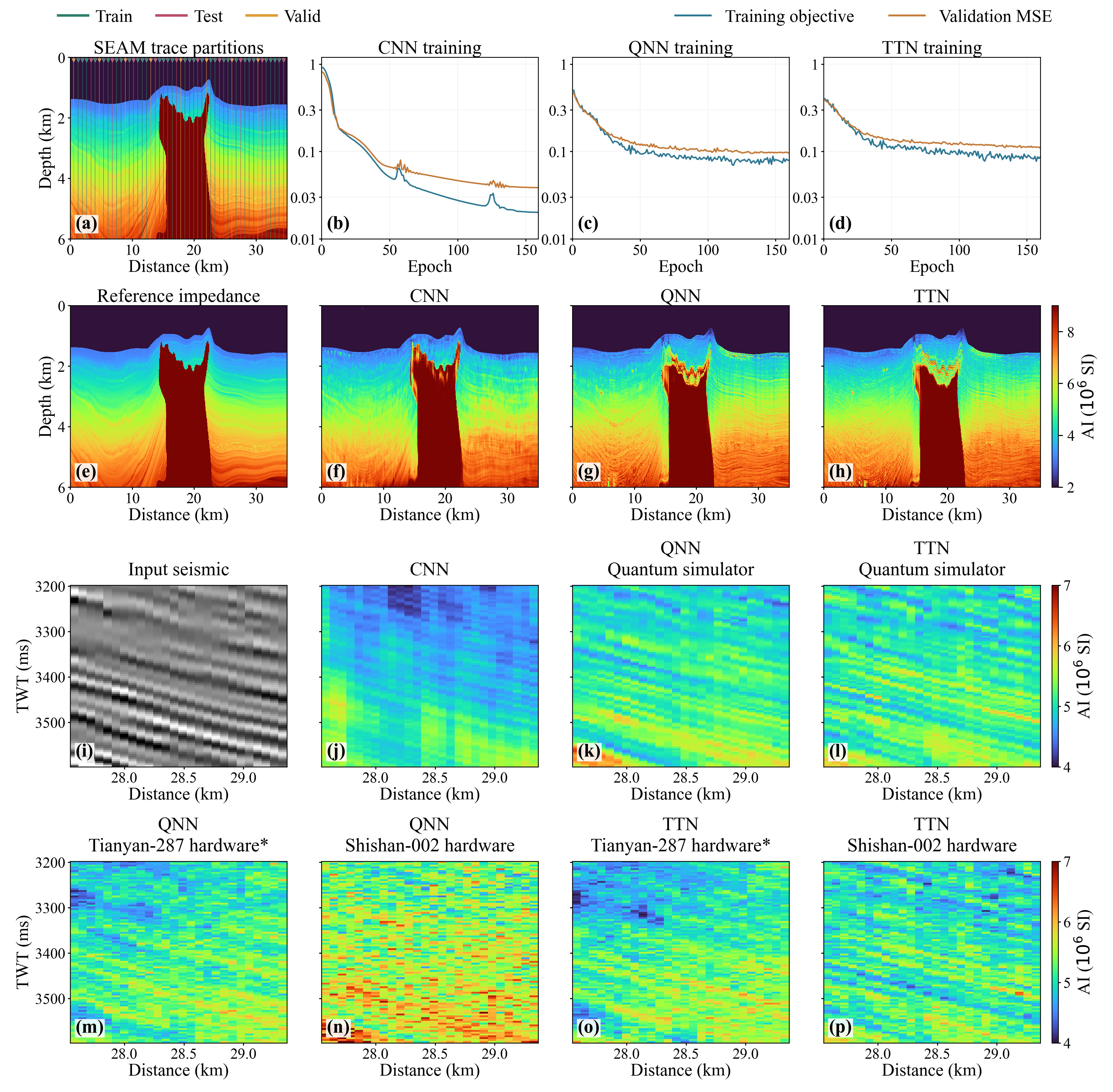}
\caption{SEAM Phase I data partitioning, training curves, and acoustic impedance inversion results. (a) Spatial distribution of training, test, and validation traces. (b--d) Training curves of CNN, QNN, and TTN (logarithmic vertical axis; blue: training objective; orange: validation MSE). (e) Reference impedance. (f--h) Full-section ideal-simulator results for CNN, QNN, and TTN. (i) Input seismic window. (j) CNN, (k) QNN simulator, and (l) TTN simulator window results (ground-truth and initial-model window comparison in Supplementary Figure~S4). (m, o) Tianyan-287 (512 shots/circuit) and (n, p) Shishan-002 (1,024 shots/circuit; directly decoded) hardware predictions. $^{*}$Panels (m, o) are moment-aligned to simulator mean and variance for structural visualization; raw unaligned metrics for both platforms are given in Supplementary Table~S5. AI denotes acoustic impedance ($\mathrm{kg\cdot m^{-2}\cdot s^{-1}}$).}
\label{fig:seam}
\end{figure}

On the ideal simulator, all models converged with stabilized validation MSE (Figure~\ref{fig:seam}b--d). Although the 1D CNN achieved the lowest validation MSE via its 61-sample receptive field and 25--98$\times$ parameter budget, both QNN and TTN recovered the background impedance trend, salt body, and primary interfaces (Figure~\ref{fig:seam}e--h) using 384/440 parameters for SEAM and 112/136 for Teapot Dome (3.52\%/4.03\% and 1.03\%/1.25\% of CNN; Supplementary Table~S3). On the 10 independent SEAM test traces, QNN and TTN raised $R^{2}$ from $0.558$ (initial model $Z_{0}$, $\mathrm{RMSE} = 1.80\times10^{6}$~SI) and $0.736$ (19-parameter ridge, $1.39\times10^{6}$~SI) to $0.967$ and $0.948$ ($0.493$ and $0.614\times10^{6}$~SI), closely tracking the parameter-matched 381-parameter MLP ($R^{2} = 0.974$, $0.440\times10^{6}$~SI) and approaching the CNN ($R^{2} = 0.988$, $0.291\times10^{6}$~SI; Supplementary Table~S4).

Field-data tests on Teapot Dome revealed both the capability and the sparse-well boundary of residual learning (Figure~\ref{fig:teapot}b--d). On representative blind-test well 62-TpX-10 and validation well 17-WX-21, QNN and TTN achieved lower RMSE than the initial model, linear ridge, parameter-matched 121-parameter MLP, and CNN ($2.23/2.26$ vs.\ $2.33$--$2.50\times10^{6}$~SI on 62-TpX-10; $2.04/2.02$ vs.\ $2.10$--$2.23\times10^{6}$~SI on 17-WX-21). By contrast, on the two remaining shallow blind-test wells (24-JX-34 and 14-LX-28-WD), all learned models trailed $Z_{0}$ under positive sparse-well extrapolation bias (Supplementary Figure~S2 and Table~S4).

\subsection{Hardware execution}
\begin{figure}[!htb]
    \centering
    \includegraphics[width=\textwidth]{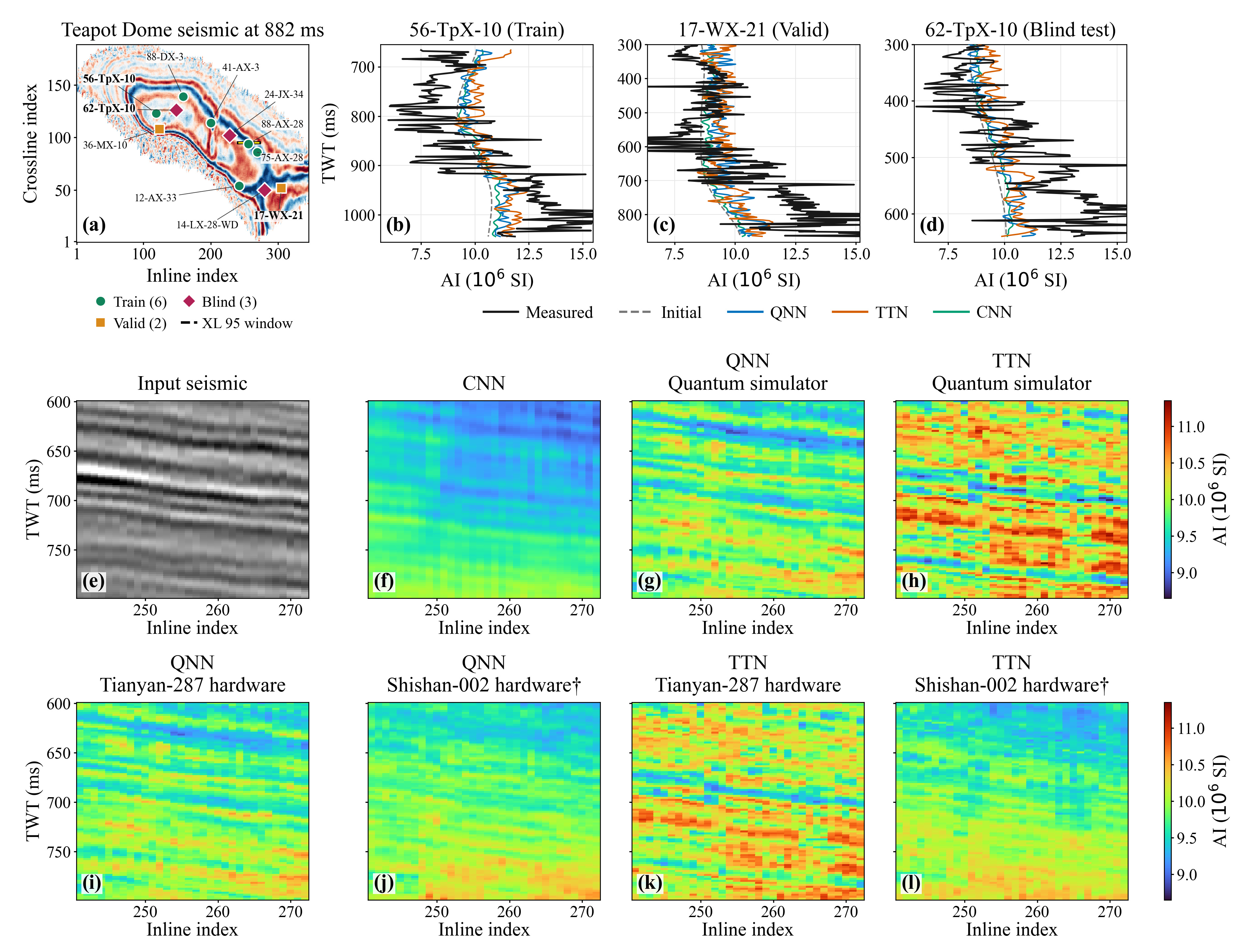}
\caption{Teapot Dome well locations, representative well-log comparisons, and acoustic impedance inversion results. (a) 882-ms seismic amplitude slice showing training (circles), validation (squares), and blind-test (diamonds) wells together with the Crossline 95 hardware window (dashed line). (b--d) Measured acoustic impedance, initial model, and CNN/QNN/TTN predictions at representative training (56-TpX-10), validation (17-WX-21), and blind-test (62-TpX-10) wells (all three blind-test wells in Supplementary Figure~S2). (e) Input seismic data. (f) CNN, (g) QNN simulator, and (h) TTN simulator window results. (i, k) Tianyan-287 (512 shots/circuit) and (j, l) Shishan-002 (1,024 shots/circuit) hardware predictions directly decoded from frozen circuits. $^{\dagger}$Panels (j, l) execute separately frozen, identically structured six-qubit checkpoints on the same window; paired simulator comparisons and readout-mitigated metrics are given in Supplementary Figure~S3 and Table~S5. AI denotes acoustic impedance ($\mathrm{kg\cdot m^{-2}\cdot s^{-1}}$).}
\label{fig:teapot}
\end{figure}

On the six-qubit Teapot Dome window, directly decoded QNN and TTN circuits preserved lateral continuity and primary impedance ranges on both superconducting processors (Figure~\ref{fig:teapot}i--l). Tianyan-287 (512 shots) achieved simulator-referenced $R^{2} = 0.945$ (QNN) and $0.865$ (TTN; $r = 0.975/0.941$, $\mathrm{RMSE} = 0.075/0.164\times10^{6}$~SI). Shishan-002 (1,024 shots) reached raw $R^{2} = 0.958$ (QNN) and $0.976$ (TTN; $r = 0.984/0.992$, $\mathrm{RMSE} = 0.064/0.054\times10^{6}$~SI), improving to $R^{2} = 0.992$ and $0.995$ ($0.028/0.025\times10^{6}$~SI) with single-qubit readout mitigation (Supplementary Table~S5). Both the 1,024-shot ideal-sampling RMSE ($0.016$--$0.018\times10^{6}$~SI) and three-run repeat-measurement standard deviation ($0.014$--$0.017\times10^{6}$~SI) remained small relative to impedance contrasts.

On the more demanding eight-qubit SEAM window, circuit topology separated hardware performance sharply. Directly decoded Shishan-002 TTN retained dipping layered trends ($R^{2} = 0.527$, $r = 0.810$, $\mathrm{RMSE} = 0.190\times10^{6}$~SI vs.\ simulator) and reduced ground-truth window RMSE by 57\% relative to the initial model (from $1.44$ to $0.62\times10^{6}$~SI, matching the simulator's $0.63\times10^{6}$~SI; Supplementary Figure~S4 and Table~S5). Conversely, deeper-routed QNN drifted positively ($R^{2} = -2.137$, $r = 0.632$; ground-truth window $\mathrm{RMSE} = 1.07\times10^{6}$~SI), while raw 512-shot Tianyan-287 SEAM runs exhibited positive mean offsets whose moment-aligned diagnostic views retained dipping trends (Figure~\ref{fig:seam}m, o).

\section{Discussion}
\subsection{Chip performance, topology matching, and inversion differences}
Differences between processors reflect coherence, gate and readout fidelities, shot budgets (512 vs.\ 1,024), and compiled circuit overhead. Tianyan-287 (105 data qubits, 182 couplers; $T_1 = 48.09~\mu\mathrm{s}$, $T_2(\mathrm{CPMG}) = 41.45~\mu\mathrm{s}$, 1Q/2Q gate errors 0.05\%/0.42\%, readout error $\sim$2\%) embeds both architectures natively on its 2D CZ graph without SWAPs (logical depths 16--40). Shishan-002 (19 qubits; Q1--Q6 execution-time calibration $T_1 = 15$--$34~\mu\mathrm{s}$, $T_2 = 2.6$--$15.2~\mu\mathrm{s}$, 1Q/CZ fidelities 0.999/0.9958--0.9980, readout error 4.5\%--9.5\%) requires SWAP routing on its 1D chain for both QNN ring closure and non-adjacent TTN pairs (0,2), (0,4). Crucially, 1D-chain routing inflates QNN to 42 (Teapot) and 116 (SEAM) physical CZ gates (depths 46 and 124), versus only 13--19 and 43 physical CZ gates (depths 22--28 and 49) for hierarchical TTN (Supplementary Table~S3). This 2.2--2.7$\times$ lower routed two-qubit overhead explains why Shishan-002 achieves markedly higher consistency for TTN than QNN on both Teapot Dome ($R^{2} = 0.976$ vs.\ $0.958$) and SEAM ($R^{2} = 0.527$ vs.\ $-2.137$), while Tianyan-287's 2D embedding maintains high six-qubit fidelity even at 512 shots (QNN $0.945$, TTN $0.865$).

\subsection{Response of band-limited residual to hardware noise and co-design implications}
Readout errors of 4.5\%--9.5\% on Shishan-002 contract Pauli-$Z$ expectations toward zero with multiplicative attenuation on higher-weight Pauli strings. Single-qubit readout mitigation \citep{Bravyi2021} directly reverses this contraction, elevating Shishan-002 Teapot Dome $R^{2}$ from $0.958/0.976$ to $0.992/0.995$ (Supplementary Table~S5). Because the initial model carries the low-frequency background, residual contraction smooths fine detail while preserving background trends; conversely, on sparse field wells such as Teapot Dome, absolute accuracy on unseen wells remains bounded by initial-model bias and 6-well extrapolation---affecting the matched classical MLP and quantum models alike (Supplementary Figure~S2 and Table~S4). Overall, hardware fidelity depends jointly on chip performance, compiled 2Q depth, shot count, and tuning state. The resulting co-design principle is to assign nonunique low-frequency structure to geological prior, adopt low-CZ tree circuits with readout mitigation, and---when scaling beyond 6--8 qubits---truncate the $2^{n}-1$ readout basis to low-weight local Pauli correlators to prevent exponential readout-parameter and noise growth.

\section{Conclusions}
Combining an RGT-constrained geological prior (built strictly from training wells) with compact six- and eight-qubit QNN and TTN residual circuits jointly addresses band-limited nonuniqueness and near-term quantum hardware constraints. Under ideal simulation, compact quantum residual learners bridge most of the gap between linear baselines and high-capacity convolutional networks on SEAM (raising test-trace $R^{2}$ from $0.558$ to $0.967/0.948$ with 1.03\%--4.03\% of CNN parameters), whereas Teapot Dome field tests demonstrate gains on representative blind and validation wells alongside shared sparse-well extrapolation limits across classical and quantum learners. On superconducting hardware, six-qubit field circuits maintain high simulator fidelity on both processors (reaching $R^{2} = 0.992/0.995$ with single-qubit readout mitigation on Shishan-002), while eight-qubit SEAM execution confirms that hierarchical tree entanglement preserves dipping stratigraphy and reduces ground-truth window RMSE by 57\% relative to $Z_{0}$ where deeper ring circuits degrade under SWAP routing. Collectively, these results establish an end-to-end hardware workflow and co-design guideline linking geological priors, low-CZ tree topologies, and readout mitigation for quantum-assisted geophysical inversion.

\section{Acknowledgements}
Computation time on the Tianyan-287 superconducting quantum computer provided by China Telecom Quantum Information Technology Group Co., Ltd., and on the Shishan-002 quantum computer provided by the Frontier Laboratory of Shishan Quantum Computing and Quantum Detection, Nanjing University, is gratefully acknowledged. The SEAM data provided by SEG Advanced Modeling Corporation and the Teapot Dome data provided by the U.S. Department of Energy and the Rocky Mountain Oilfield Testing Center are also acknowledged.

\section{Data and Materials Availability}
The SEAM Phase I and Teapot Dome data are available through \href{https://seg.org/seam/open-data/}{SEG SEAM Open Data} and the \href{https://wiki.seg.org/wiki/Teapot_dome_3D_survey}{SEG Wiki}, respectively. The feature-extraction, circuit-encoding, classical-baseline, and hardware-decoding source code together with hardware evaluation tables are provided as a supplemental code archive (\texttt{Code\_Supplement.zip}) and will be released in a public repository upon publication.

\bibliographystyle{apalike}
\bibliography{references}

\begin{thebibliography}{}

\bibitem[Albino et~al., 2022]{Albino2022}
Albino, A.~S., Pires, O.~M., de~Souza, R.~T., Santos, P.~N., Neto, A. J.~S., and Nascimento, E. G.~S. (2022).
\newblock {Employing gate-based quantum computing for travel time seismic inversion}.
\newblock In {\em Third EAGE Workshop on HPC in Americas}, pages 1--5.
\newblock \href{https://doi.org/10.3997/2214-4609.2022.80007}{doi: 10.3997/2214-4609.2022.80007}.

\bibitem[Alulaiw and Sen, 2015]{Alulaiw2015}
Alulaiw, B. and Sen, M.~K. (2015).
\newblock {Prestack seismic inversion by quantum annealing: Application to Cana field}.
\newblock In {\em SEG Technical Program Expanded Abstracts}, pages 3507--3511.
\newblock \href{https://doi.org/10.1190/segam2015-5831164.1}{doi: 10.1190/segam2015-5831164.1}.

\bibitem[Bravyi et~al., 2021]{Bravyi2021}
Bravyi, S., Sheldon, S., Kandala, A., McKay, D.~C., and Gambetta, J.~M. (2021).
\newblock {Mitigating measurement errors in multiqubit experiments}.
\newblock {\em Physical Review A}, 103(4):042605.
\newblock \href{https://doi.org/10.1103/PhysRevA.103.042605}{doi: 10.1103/PhysRevA.103.042605}.

\bibitem[Cheng et~al., 2022]{Cheng2022}
Cheng, J.-W., Zhang, F., and Li, X.-Y. (2022).
\newblock {Nonlinear amplitude inversion using a hybrid quantum genetic algorithm and the exact Zoeppritz equation}.
\newblock {\em Petroleum Science}, 19(3):1048--1064.
\newblock \href{https://doi.org/10.1016/j.petsci.2021.12.014}{doi: 10.1016/j.petsci.2021.12.014}.

\bibitem[Crawford et~al., 2021]{Crawford2021}
Crawford, O., van Straaten, B., Wang, D., Parks, T., Campbell, E., and Brierley, S. (2021).
\newblock {Efficient quantum measurement of Pauli operators in the presence of finite sampling error}.
\newblock {\em Quantum}, 5:385.
\newblock \href{https://doi.org/10.22331/q-2021-01-20-385}{doi: 10.22331/q-2021-01-20-385}.

\bibitem[Das et~al., 2019]{Das2019}
Das, V., Pollack, A., Wollner, U., and Mukerji, T. (2019).
\newblock {Convolutional neural network for seismic impedance inversion}.
\newblock {\em Geophysics}, 84(6):R869--R880.
\newblock \href{https://doi.org/10.1190/geo2018-0838.1}{doi: 10.1190/geo2018-0838.1}.

\bibitem[Dou et~al., 2026]{Dou2026}
Dou, Y., Wu, X., Gao, H., and Bi, Z. (2026).
\newblock {Learning stratigraphically consistent relative geologic time from 3D seismic data via sinusoidal mapping}.
\newblock arXiv preprint \href{https://arxiv.org/abs/2605.01273}{arXiv:2605.01273}.

\bibitem[Dukalski et~al., 2023]{Dukalski2023}
Dukalski, M., Rovetta, D., van~der Linde, S., M{\"o}ller, M., Neumann, N., and Phillipson, F. (2023).
\newblock {Quantum computer-assisted global optimization in geophysics illustrated with stack-power maximization for refraction residual statics estimation}.
\newblock {\em Geophysics}, 88(2):V75--V91.
\newblock \href{https://doi.org/10.1190/geo2022-0253.1}{doi: 10.1190/geo2022-0253.1}.

\bibitem[Grant et~al., 2018]{Grant2018}
Grant, E., Benedetti, M., Cao, S., Hallam, A., Lockhart, J., Stojevic, V., Green, A.~G., and Severini, S. (2018).
\newblock {Hierarchical quantum classifiers}.
\newblock {\em npj Quantum Information}, 4:65.
\newblock \href{https://doi.org/10.1038/s41534-018-0116-9}{doi: 10.1038/s41534-018-0116-9}.

\bibitem[Greer and O'Malley, 2020]{Greer2020}
Greer, S. and O'Malley, D. (2020).
\newblock {An approach to seismic inversion with quantum annealing}.
\newblock In {\em SEG Technical Program Expanded Abstracts}, pages 2845--2849.
\newblock \href{https://doi.org/10.1190/segam2020-3424413.1}{doi: 10.1190/segam2020-3424413.1}.

\bibitem[Greer and O'Malley, 2023]{Greer2023}
Greer, S. and O'Malley, D. (2023).
\newblock {Early steps toward practical subsurface computations with quantum computing}.
\newblock {\em Frontiers in Computer Science}, 5:1235784.
\newblock \href{https://doi.org/10.3389/fcomp.2023.1235784}{doi: 10.3389/fcomp.2023.1235784}.

\bibitem[Jiang and Lin, 2024]{Jiang2024}
Jiang, W. and Lin, Y. (2024).
\newblock {QuGeo: An end-to-end quantum learning framework for geoscience --- A case study on full-waveform inversion}.
\newblock In {\em Proceedings of the 61st ACM/IEEE Design Automation Conference}, pages 1--6.
\newblock \href{https://doi.org/10.1145/3649329.3657363}{doi: 10.1145/3649329.3657363}.

\bibitem[Liu and Zhang, 2025]{Liu2025}
Liu, Z. and Zhang, J. (2025).
\newblock {Application of quantum neural networks and variational quantum regression in seismic inversion}.
\newblock In {\em Fifth International Meeting for Applied Geoscience \& Energy, Expanded Abstracts, Society of Exploration Geophysicists}, pages 154--158.
\newblock \href{https://doi.org/10.1190/image2025-4301526.1}{doi: 10.1190/image2025-4301526.1}.

\bibitem[McClean et~al., 2018]{McClean2018}
McClean, J.~R., Boixo, S., Smelyanskiy, V.~N., Babbush, R., and Neven, H. (2018).
\newblock {Barren plateaus in quantum neural network training landscapes}.
\newblock {\em Nature Communications}, 9:4812.
\newblock \href{https://doi.org/10.1038/s41467-018-07090-4}{doi: 10.1038/s41467-018-07090-4}.

\bibitem[Moradi et~al., 2018]{Moradi2018}
Moradi, S., Trad, D., and Innanen, K.~A. (2018).
\newblock {Quantum computing in geophysics: Algorithms, computational costs, and future applications}.
\newblock In {\em SEG Technical Program Expanded Abstracts}, pages 4649--4653.
\newblock \href{https://doi.org/10.1190/segam2018-2998507.1}{doi: 10.1190/segam2018-2998507.1}.

\bibitem[Nguyen and Tura, 2025]{Nguyen2025}
Nguyen, H.~A. and Tura, A. (2025).
\newblock {Seismic traveltime inversion with quantum annealing}.
\newblock {\em Scientific Reports}, 15:17984.
\newblock \href{https://doi.org/10.1038/s41598-025-01188-8}{doi: 10.1038/s41598-025-01188-8}.

\bibitem[Nie and Yue, 2009]{Nie2009}
Nie, R. and Yue, J. (2009).
\newblock {Quantum particle swarm optimization impedance inversion and its implementation}.
\newblock {\em Computer Engineering and Applications}, 45(5):23--25, 28.
\newblock In Chinese.

\bibitem[Oldenburg et~al., 1983]{Oldenburg1983}
Oldenburg, D.~W., Scheuer, T., and Levy, S. (1983).
\newblock {Recovery of the acoustic impedance from reflection seismograms}.
\newblock {\em Geophysics}, 48(10):1318--1337.
\newblock \href{https://doi.org/10.1190/1.1441413}{doi: 10.1190/1.1441413}.

\bibitem[P{\'e}rez-Salinas et~al., 2020]{PerezSalinas2020}
P{\'e}rez-Salinas, A., Cervera-Lierta, A., Gil-Fuster, E., and Latorre, J.~I. (2020).
\newblock {Data re-uploading for a universal quantum classifier}.
\newblock {\em Quantum}, 4:226.
\newblock \href{https://doi.org/10.22331/q-2020-02-06-226}{doi: 10.22331/q-2020-02-06-226}.

\bibitem[Preskill, 2018]{Preskill2018}
Preskill, J. (2018).
\newblock {Quantum computing in the NISQ era and beyond}.
\newblock {\em Quantum}, 2:79.
\newblock \href{https://doi.org/10.22331/q-2018-08-06-79}{doi: 10.22331/q-2018-08-06-79}.

\bibitem[Ramachandran et~al., 2017]{Ramachandran2017}
Ramachandran, P., Zoph, B., and Le, Q.~V. (2017).
\newblock {Searching for activation functions}.
\newblock arXiv preprint arXiv:1710.05941.
\newblock \href{https://doi.org/10.48550/arXiv.1710.05941}{doi: 10.48550/arXiv.1710.05941}.

\bibitem[Souza et~al., 2022]{Souza2022}
Souza, A.~M., Martins, E.~O., Roditi, I., Sá, N., Sarthour, R.~S., and Oliveira, I.~S. (2022).
\newblock {An application of quantum annealing computing to seismic inversion}.
\newblock {\em Frontiers in Physics}, 9:748285.
\newblock \href{https://doi.org/10.3389/fphy.2021.748285}{doi: 10.3389/fphy.2021.748285}.

\bibitem[{Tianyan Quantum Group}, 2025]{Tianyan2025}
{Tianyan Quantum Group} (2025).
\newblock {Tianyan: Cloud services with quantum advantage}.
\newblock arXiv preprint arXiv:2512.10504.
\newblock \href{https://doi.org/10.48550/arXiv.2512.10504}{doi: 10.48550/arXiv.2512.10504}.

\bibitem[Vashisth and Lessard, 2024]{Vashisth2024}
Vashisth, D. and Lessard, R. (2024).
\newblock {Seismic impedance estimation from poststack seismic data using quantum computing}.
\newblock In {\em Fourth International Meeting for Applied Geoscience \& Energy, Expanded Abstracts}, pages 55--59.
\newblock \href{https://doi.org/10.1190/image2024-4093838.1}{doi: 10.1190/image2024-4093838.1}.

\bibitem[Vashisth et~al., 2026]{Vashisth2026}
Vashisth, D., Lessard, R., and Mukerji, T. (2026).
\newblock {Pre-stack and post-stack seismic inversion using quantum computing}.
\newblock {\em Geophysics}, 91(4):R163--R173.
\newblock \href{https://doi.org/10.1190/GEO-2025-0186}{doi: 10.1190/GEO-2025-0186}.

\bibitem[Vashisth et~al., 2025]{Vashisth2025}
Vashisth, D., Sharma, R., Iyer, T.~G., Mukerji, T., and Sen, M.~K. (2025).
\newblock {Seismic inversion using hybrid quantum neural networks}.
\newblock arXiv preprint arXiv:2503.05009.
\newblock \href{https://doi.org/10.48550/arXiv.2503.05009}{doi: 10.48550/arXiv.2503.05009}.

\bibitem[Wang et~al., 2021]{Wang2021}
Wang, S., Fontana, E., Cerezo, M., Sharma, K., Sone, A., Cincio, L., and Coles, P.~J. (2021).
\newblock {Noise-induced barren plateaus in variational quantum algorithms}.
\newblock {\em Nature Communications}, 12:6961.
\newblock \href{https://doi.org/10.1038/s41467-021-27045-6}{doi: 10.1038/s41467-021-27045-6}.

\bibitem[Wang et~al., 2024]{Wang2024}
Wang, S., Liu, C., Li, P., Chen, C., and Song, C. (2024).
\newblock {Stable and efficient seismic impedance inversion using quantum annealing with L1 norm regularization}.
\newblock {\em Journal of Geophysics and Engineering}, 21(1):330--343.
\newblock \href{https://doi.org/10.1093/jge/gxae003}{doi: 10.1093/jge/gxae003}.

\bibitem[Wang and Wen, 2025]{Wang2025}
Wang, Y. and Wen, X. (2025).
\newblock {Quantum computational methods for inverse problems}.
\newblock {\em Journal on Numerical Methods and Computer Applications}, 46(2):95--115.
\newblock In Chinese; \href{https://doi.org/10.12288/szjs.s2024-0957}{doi: 10.12288/szjs.s2024-0957}.

\bibitem[Wei et~al., 2006]{Wei2006}
Wei, C., Zhu, P.-M., and Wang, J.-Y. (2006).
\newblock {Quantum annealing inversion and its implementation}.
\newblock {\em Chinese Journal of Geophysics}, 49(2):499--506.
\newblock \href{https://doi.org/10.1002/cjg2.860}{doi: 10.1002/cjg2.860}.

\bibitem[Wen and Wang, 2025]{Wen2025}
Wen, X. and Wang, Y. (2025).
\newblock {Seismic wave propagation simulation with quantum computing}.
\newblock {\em Journal of Geophysical Research: Machine Learning and Computation}, 2(2):e2024JH000473.
\newblock \href{https://doi.org/10.1029/2024JH000473}{doi: 10.1029/2024JH000473}.

\bibitem[Wu et~al., 2021]{Wu2021}
Wu, X., Yan, S., Bi, Z., Zhang, S., and Si, H. (2021).
\newblock {Deep learning for multidimensional seismic impedance inversion}.
\newblock {\em Geophysics}, 86(5):R735--R745.
\newblock \href{https://doi.org/10.1190/geo2020-0564.1}{doi: 10.1190/geo2020-0564.1}.

\bibitem[Xue et~al., 2025]{Xue2025}
Xue, Y.-J., Zhang, H., Zhang, J.-Q., Wang, X.-J., Cao, J.-X., and Liu, Z.-G. (2025).
\newblock {Local quantum filtering and denoising of seismic data}.
\newblock {\em Geophysics}, 90(5):V455--V472.
\newblock \href{https://doi.org/10.1190/geo2024-0723.1}{doi: 10.1190/geo2024-0723.1}.

\bibitem[Yu and Koltun, 2016]{Yu2016}
Yu, F. and Koltun, V. (2016).
\newblock {Multi-scale context aggregation by dilated convolutions}.
\newblock In {\em International Conference on Learning Representations}.
\newblock \url{https://arxiv.org/abs/1511.07122}.

\bibitem[Zhang et~al., 2018]{Zhang2018}
Zhang, G., Zhao, C., Tu, Q., Liu, J., Zhang, J., and Pei, Z. (2018).
\newblock {Prestack stochastic inversion based on the quantum annealing Metropolis--Hastings algorithm}.
\newblock {\em Oil Geophysical Prospecting}, 53(1):153--160.
\newblock In Chinese; \href{https://doi.org/10.13810/j.cnki.issn.1000-7210.2018.01.019}{doi: 10.13810/j.cnki.issn.1000-7210.2018.01.019}.

\end{thebibliography}

\clearpage
\setcounter{equation}{0}
\setcounter{table}{0}
\setcounter{figure}{0}
\renewcommand{\theequation}{S\arabic{equation}}
\renewcommand{\thetable}{S\arabic{table}}
\renewcommand{\thefigure}{S\arabic{figure}}
\renewcommand{\theHequation}{supp.\arabic{equation}}
\renewcommand{\theHtable}{supp.\arabic{table}}
\renewcommand{\theHfigure}{supp.\arabic{figure}}
\begin{center}
    {\Large\bfseries Supplementary Material\par}
\end{center}
\vspace{6pt}

\section*{S1 Seismic attributes, PCA compression, and input encoding}

Let the seismic trace be $s(t)$, with full-trace mean $s_{0}$ ($N$ is the number of samples per trace). The demeaned amplitude $c(t)$ and the local root-mean-square amplitude $q(t)$ are computed by Eqs.~(\ref{eq:S1}) and (\ref{eq:S2}), respectively:
\begin{equation}
c(t)=s(t)-s_{0},\qquad s_{0}=\frac{1}{N}\sum_{k=1}^{N}s(t_{k}).
\label{eq:S1}
\end{equation}
\begin{equation}
q(t)=\sqrt{U_{L}[c^{2}](t)+10^{-8}}.
\label{eq:S2}
\end{equation}
Here $U_{L}$ denotes the moving-average operator of length $L$, where $L$ is the odd number of samples closest to 120~ms (31 for SEAM and 61 for Teapot Dome). The normalized amplitude $a(t)$, analytic signal $h(t)$, and envelope $e(t)$ are defined as:
\begin{equation}
a(t)=\operatorname{clip}\!\left(\frac{c(t)}{\max\left[q(t),\,0.15P_{80}(q)+10^{-6}\right]},-4,4\right),
\label{eq:S3}
\end{equation}
\begin{equation}
h(t)=a(t)+\mathrm{i}\mathcal{H}[a](t),\qquad e(t)=|h(t)|.
\label{eq:S4}
\end{equation}
Here $P_{80}(q)$ is the 80th percentile of $q(t)$ within the trace, and $\mathcal{H}$ is the Hilbert transform. The relative impedance proxy is obtained by stabilized deconvolution and reflectivity integration: the reflectivity $R_{r}(t)$ is first computed from the 25-Hz zero-phase Ricker wavelet spectrum $W(f)$ (Eq.~\ref{eq:S5}), and then integrated along time and standardized to $u(t)$ (Eq.~\ref{eq:S6}) to supplement mid- and high-frequency impedance variation:
\begin{equation}
R_{r}(t)=\mathcal{F}^{-1}\!\left\{\frac{\mathcal{F}[c](f)W^{*}(f)}{|W(f)|^{2}+0.06\max_{f}|W(f)|^{2}}\right\},
\label{eq:S5}
\end{equation}
\begin{equation}
v(t_{k})=2\sum_{j=1}^{k}R_{r}(t_{j}),\qquad u(t)=\frac{v(t)-v_{0}}{\operatorname{std}(v)+10^{-6}}.
\label{eq:S6}
\end{equation}

Each seismic trace is represented by 27 attribute channels whose definitions and parameters are listed in Table~\ref{tab:S1}. Positive/negative time shifts read later/earlier samples, respectively, with out-of-range indices clamped to the nearest endpoint; moving averages and Gaussian filters use reflect padding, and Gaussian standard deviations are divided by the sampling interval $\Delta t$ and rounded to at least one sample. In Eq.~\ref{eq:S6}, $v_{0}$ is the full-trace mean of $v(t)$ and $u(t)$ is the standardized relative impedance proxy; channel 24 and channel 7 coincide within floating-point error and represent the same normalized zero-shift amplitude channel.

\begin{table}[!htbp]
\centering
\caption{Definitions of the 27 seismic trace attribute channels.}
\label{tab:S1}
\small
\setlength{\tabcolsep}{3pt}
\renewcommand{\arraystretch}{0.95}
\begin{tabular}{@{}l>{\raggedright\arraybackslash}p{0.43\textwidth}>{\raggedright\arraybackslash}p{0.44\textwidth}@{}}
\hline
\textbf{No.} & \textbf{Attribute channel} & \textbf{Definition or parameter}\\
\hline
01 & Full-trace peak-normalized amplitude & $c(t)/[\max|c(t)|+10^{-6}]$\\
02 & Normalized cumulative energy & $\sum_{j\le k}c(t_{j})^{2}/[\sum_{j}c(t_{j})^{2}+10^{-8}]$\\
03 & Normalized amplitude, $-96$ ms shift & $a(t-96\,\mathrm{ms})$\\
04 & Normalized amplitude, $-48$ ms shift & $a(t-48\,\mathrm{ms})$\\
05 & Normalized amplitude, $-24$ ms shift & $a(t-24\,\mathrm{ms})$\\
06 & Normalized amplitude, $-12$ ms shift & $a(t-12\,\mathrm{ms})$\\
07 & Normalized amplitude, zero shift & $a(t)$\\
08 & Normalized amplitude, $+12$ ms shift & $a(t+12\,\mathrm{ms})$\\
09 & Normalized amplitude, $+24$ ms shift & $a(t+24\,\mathrm{ms})$\\
10 & Normalized amplitude, $+48$ ms shift & $a(t+48\,\mathrm{ms})$\\
11 & Normalized amplitude, $+96$ ms shift & $a(t+96\,\mathrm{ms})$\\
12 & Gaussian-smoothed amplitude, 8 ms & $G_{8\,\mathrm{ms}}[a]$\\
13 & Gaussian-smoothed envelope, 8 ms & $G_{8\,\mathrm{ms}}[e]$\\
14 & Gaussian-smoothed relative impedance proxy, 8 ms & $G_{8\,\mathrm{ms}}[u]$\\
15 & Gaussian-smoothed amplitude, 25 ms & $G_{25\,\mathrm{ms}}[a]$\\
16 & Gaussian-smoothed envelope, 25 ms & $G_{25\,\mathrm{ms}}[e]$\\
17 & Gaussian-smoothed relative impedance proxy, 25 ms & $G_{25\,\mathrm{ms}}[u]$\\
18 & Gaussian-smoothed amplitude, 60 ms & $G_{60\,\mathrm{ms}}[a]$\\
19 & Gaussian-smoothed envelope, 60 ms & $G_{60\,\mathrm{ms}}[e]$\\
20 & Gaussian-smoothed relative impedance proxy, 60 ms & $G_{60\,\mathrm{ms}}[u]$\\
21 & Gaussian-smoothed amplitude, 150 ms & $G_{150\,\mathrm{ms}}[a]$\\
22 & Gaussian-smoothed envelope, 150 ms & $G_{150\,\mathrm{ms}}[e]$\\
23 & Gaussian-smoothed relative impedance proxy, 150 ms & $G_{150\,\mathrm{ms}}[u]$\\
24 & Real part of analytic signal & $\operatorname{Re}h(t)$\\
25 & Imaginary part of analytic signal & $\operatorname{Im}h(t)$\\
26 & Relative impedance proxy & $u(t)$\\
27 & Normalized time coordinate & Linear mapping of first--last samples to $[-1,1]$\\
\hline
\end{tabular}
\end{table}

Each channel is first standardized using valid fitting-set samples, followed by PCA retaining the first 17 principal components; cumulative variance explained for the two datasets is reported in Table~\ref{tab:S2}. The $j$-th principal component score $p_{j}$ is compressed by Eq.~\ref{eq:S7} into the seismic input component $x_{j}$:
\begin{equation}
x_{j}=1.2\arctan\!\left[\frac{p_{j}}{1.5\left(s(p_{j})+10^{-6}\right)}\right],\quad j=1,2,\ldots,17.
\label{eq:S7}
\end{equation}
Here $s(p_{j})$ is the fitting-set standard deviation of $p_{j}$. The initial-model feature $x_{0}$ is computed from the physical initial impedance $Z_{0}$ at the same sample by Eq.~\ref{eq:S8} and combined with the 17 seismic principal components into the 18-dimensional input vector $\boldsymbol{x}$:
\begin{equation}
x_{0}=1.2\tanh\!\left[\frac{\ln Z_{0}-\mu_{0}}{2\max(\sigma_{0},10^{-3})}\right],\qquad \boldsymbol{x}=[x_{0},x_{1},\ldots,x_{17}]^{\mathrm{T}}\in\mathbb{R}^{18}.
\label{eq:S8}
\end{equation}
Here $\mu_{0}$ and $\sigma_{0}$ are the mean and standard deviation of $\ln Z_{0}$ over valid fitting-set samples. All standardization, PCA, and compression parameters are fixed after fitting: per-trace demeaning, local RMS normalization, and full-trace statistics are recomputed for each new trace.

\begin{table}[!htbp]
\centering
\caption{Retained PCA dimensions and cumulative variance explained.}
\label{tab:S2}
{\resizebox{\linewidth}{!}{%
\begin{tabular}{@{}lccc@{}}
\hline
\textbf{Dataset} & \textbf{Input channels} & \textbf{Retained principal components} & \textbf{Cumulative variance explained}\\
\hline
SEAM Phase I & 27 & 17 & 97.88\%\\
Teapot Dome & 27 & 17 & 96.94\%\\
\hline
\end{tabular}
}}
\end{table}

\section*{S2 Logical and compiled circuit resources, loss definitions, and classical baselines}

Both QNN and TTN start from the all-zero state; at each sample, the 18-dimensional input is assigned by fixed indices to rotation gates, and each $R_Y$ gate has a trainable encoding gain and bias. In each QNN repetition layer, $R_Y$ rotations are first applied to all qubits, followed by CZ gates between adjacent qubits and the closing qubit pair, and then a second set of $R_Y$ rotations; SEAM uses 8 qubits and 4 layers, and Teapot Dome uses 6 qubits and 2 layers. The TTN aggregates features hierarchically through tree coupling: after $R_Y$ rotations on all qubits, adjacent active qubits are paired to perform $R_Y$, CZ, and one additional $R_Y$ rotation; the 6-qubit pairing path is (0,1), (2,3), (4,5) $\rightarrow$ (0,2) $\rightarrow$ (0,4), and the 8-qubit TTN follows the same rule (four pairs $\rightarrow$ two pairs $\rightarrow$ one pair). To construct $L$ tree stages ($L=2$ for Teapot Dome and $L=4$ for SEAM), all $n$ qubits are re-activated at the start of each stage after the initial all-qubit $R_Y$ layer, yielding $n + 3L(n-1)$ $R_Y$ gates and $L(n-1)$ CZ gates (Table~\ref{tab:S3}). Classical affine readout weights account for $2^{n}$ of the total $P = 2N_R + 2^{n}$ trainable parameters (64/112 for 6-qubit QNN; 256/384 for 8-qubit QNN).

\begin{table}[!htbp]
\centering
\caption{Logical and compiled quantum circuit resources, parameter counts, and classical baselines.}
\label{tab:S3}
{\resizebox{\linewidth}{!}{%
\begin{tabular}{@{}llllccc@{}}
\hline
\textbf{Model} & \textbf{Dataset} & \textbf{Qubits / Arch.} & \textbf{RY / Logical CZ} & \textbf{2D Depth (Tianyan)} & \textbf{1D-Chain CZ / Depth (Shishan$^{*}$)} & \textbf{Params}\\
\hline
QNN & SEAM & 8q, $L=4$ ring & 64 / 32 & 40 (0 SWAP) & 116 / 124 (28 SWAP) & 384\\
TTN & SEAM & 8q, $L=4$ tree & 92 / 28 & 37 (0 SWAP) & 43 / 49 (5 SWAP) & 440\\
QNN & Teapot Dome & 6q, $L=2$ ring & 24 / 12 & 16 (0 SWAP) & 42 / 46 (10 SWAP) & 112\\
TTN & Teapot Dome & 6q, $L=2$ tree & 36 / 10 & 19 (0 SWAP) & 13--19 / 22--28 (1--3 SWAP) & 136\\
Linear Ridge & Both & 18-D linear & --- & --- & --- & 19\\
Compact MLP & SEAM / Teapot & 18$\to$19$\to$1 / 18$\to$6$\to$1 & --- & --- & --- & 381 / 121\\
CNN & Both & 4 dilated layers & --- & --- & --- & 10,921\\
\hline
\end{tabular}
}}
\vspace{2pt}
\par\noindent\footnotesize $^{*}$1D-chain routed counts assume nearest-neighbor SWAP decomposition (3 CZ per SWAP) on a linear chain; range for 6-qubit TTN reflects optimal vs.\ identity initial qubit ordering.
\end{table}

\noindent\textbf{Loss function definitions (main-text Eq.~6) and classical baselines.} Let $y_{i}$ and $\widehat{y}_{i}$ denote ground-truth and predicted standardized log-impedance residuals over valid (unmasked) training samples, and let $Z_{\mathrm{true}}$ and $\widehat{Z} = Z_{0}\exp[\mu_{r} + \sigma_{r}\operatorname{clip}(\widehat{y},-5,5)]$ denote true and reconstructed acoustic impedance along contiguous trace segments. The composite training objective is $\mathcal{L} = \mathcal{L}_{\mathrm{data}} + 0.6\mathcal{L}_{\nabla\log Z} + 3.0\mathcal{L}_{\mathrm{forward}} + \lambda_{w}\|\mathbf{W}\|_{2}^{2}$ ($\lambda_{w} = 0.0002$), where
\begin{equation}
\mathcal{L}_{\mathrm{data}} = \mathrm{mean}\!\left[(\widehat{y} - y)^{2}\right],\qquad
\mathcal{L}_{\nabla\log Z} = \mathrm{mean}\!\left[(\Delta_{t}\ln\widehat{Z} - \Delta_{t}\ln Z_{\mathrm{true}})^{2}\right],
\label{eq:S9}
\end{equation}
\begin{equation}
\mathcal{L}_{\mathrm{forward}} = \mathrm{mean}\!\left[\left(s_{\mathrm{syn}}(\widehat{Z}) - s_{\mathrm{syn}}(Z_{\mathrm{true}})\right)^{2}\right],
\label{eq:S10}
\end{equation}
with equal total weight across fitting wells, vertical first differences $\Delta_{t}$ over adjacent valid samples, and synthetic seismograms $s_{\mathrm{syn}}(Z)$ computed via reflectivity $R_{k} = (Z_{k}-Z_{k-1})/(Z_{k}+Z_{k-1})$ convolved with the 25-Hz zero-phase Ricker wavelet on contiguous trace segments. The RGT-constrained 3D initial model $Z_{0}$ is constructed strictly from fitting wells (plus 14 low-weight auxiliary training wells on Teapot Dome), excluding all validation and blind-test wells. Samplewise linear ridge regression (19 parameters; regularization tuned on validation RMSE) and parameter-matched single-hidden-layer tanh MLPs (18$\to$19$\to$1, 381 parameters for SEAM; 18$\to$6$\to$1, 121 parameters for Teapot Dome; Adam selecting the lowest validation RMSE checkpoint across seeds) share identical 18-D samplewise inputs, splits, and reconstruction transforms. The 1D dilated CNN (10,921 parameters, 61-sample receptive field) maps the $T\times18$ feature sequence via four 24-channel dilated layers (kernel 5, dilations 1/2/4/8, Swish) and a kernel-1 linear output.

\clearpage
\section*{S3 Input seismic sections and cropping windows}

\begin{figure}[!htbp]
\centering
\includegraphics[width=\textwidth]{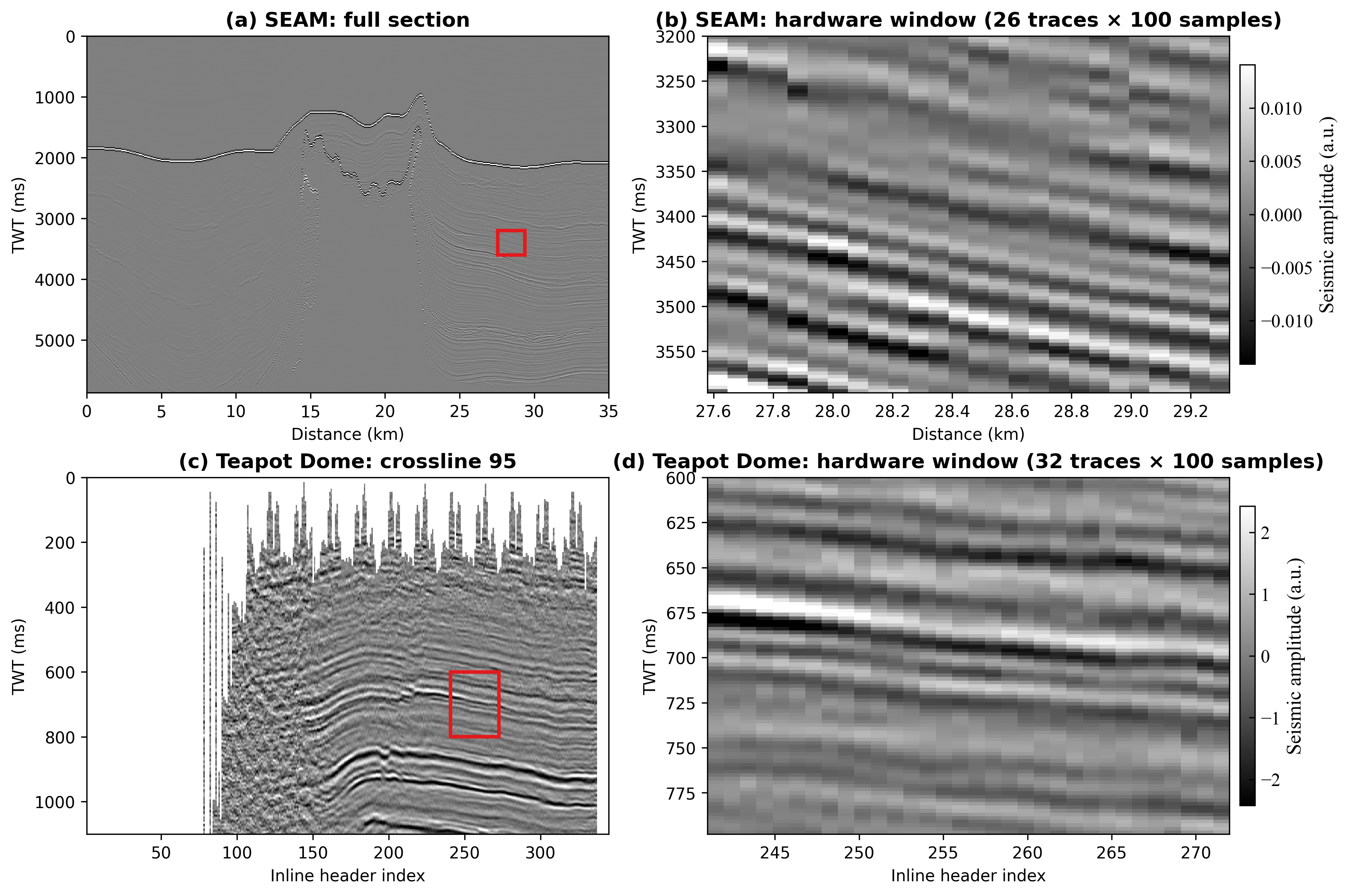}
\caption{Cropping locations and window morphology of the input seismic data used on hardware. (a) Full SEAM input section with the hardware crop window (red box); (b) actual SEAM hardware input window (26 traces $\times$ 100 samples); (c) Teapot Dome Crossline 95 section with the crop window (red box); (d) actual Teapot Dome hardware input window (32 traces $\times$ 100 samples).}
\label{fig:S1}
\end{figure}

Figure~\ref{fig:S1} shows the full SEAM Phase I and Teapot Dome Crossline 95 input seismic sections together with the cropped windows executed on Tianyan-287 and Shishan-002 ($26\times100$ and $32\times100$ samples, respectively).

\clearpage
\section*{S4 Quantitative simulator accuracy, matched classical baselines, and Teapot Dome blind-test wells}

\begin{figure}[!htbp]
\centering
\includegraphics[width=\textwidth]{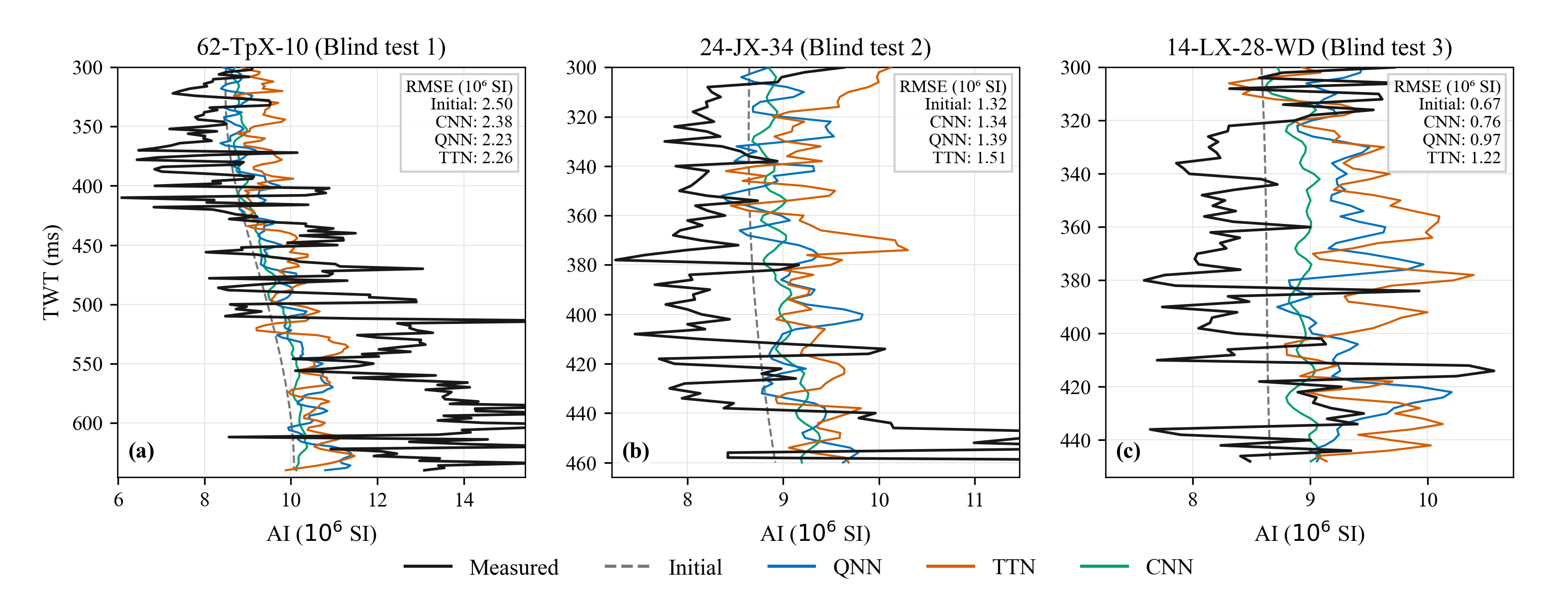}
\caption{Complete Teapot Dome blind-test well comparisons across all three fixed blind-test wells: (a) 62-TpX-10 (300--640~ms), (b) 24-JX-34 (300--460~ms), and (c) 14-LX-28-WD (300--448~ms). Curves compare measured log impedance (black), RGT-constrained initial model (dashed gray), CNN (green), QNN (blue), and TTN (orange). Insets list per-well RMSE in $10^{6}\;\mathrm{kg\cdot m^{-2}\cdot s^{-1}}$.}
\label{fig:S2}
\end{figure}

Table~\ref{tab:S4} compares the RGT-constrained initial model $Z_{0}$, samplewise linear ridge regression (19 parameters), parameter-matched classical MLPs (381 parameters for SEAM; 121 for Teapot Dome), 1D dilated CNN (10,921 parameters), and quantum QNN/TTN models on the 10 independent SEAM test traces, full SEAM section, and Teapot Dome wells (including all three blind-test wells plus representative validation and training wells). On SEAM test traces, $Z_{0}$ alone yields $R^{2} = 0.558$ and linear ridge reaches $0.736$, whereas nonlinear QNN/TTN jump to $0.967/0.948$---closely tracking the 381-parameter MLP ($0.974$) and approaching the CNN ($0.988$). On Teapot Dome, QNN/TTN outperform $Z_{0}$, ridge, the 121-parameter MLP (which overfits training well 56-TpX-10), and CNN on blind-test well 62-TpX-10 and validation well 17-WX-21, while all nonlinear models (including the matched classical MLP) share similar positive-bias extrapolation behavior on shallow blind wells 24-JX-34 and 14-LX-28-WD (Figure~\ref{fig:S2}).

\begin{table}[!htbp]
\centering
\caption{Ideal-simulator accuracy across initial model, matched classical baselines, CNN, QNN, and TTN (AI units: $10^{6}\;\mathrm{kg\cdot m^{-2}\cdot s^{-1}}$).}
\label{tab:S4}
{\resizebox{\linewidth}{!}{%
\begin{tabular}{@{}llcccccc@{}}
\hline
\textbf{Dataset / Well (Split)} & \textbf{Model (Params)} & \textbf{$N$} & \textbf{MAE} & \textbf{RMSE} & \textbf{Bias} & \textbf{$R^{2}$} & \textbf{Pearson $r$}\\
\hline
SEAM 10 test traces & Initial $Z_{0}$ (0) & 6,000 & 1.167 & 1.797 & $-0.484$ & 0.558 & 0.771\\
SEAM 10 test traces & Linear Ridge (19) & 6,000 & 0.857 & 1.389 & $-0.230$ & 0.736 & 0.863\\
SEAM 10 test traces & Compact MLP (381) & 6,000 & 0.251 & 0.440 & $-0.046$ & 0.974 & 0.987\\
SEAM 10 test traces & QNN 8q $L=4$ (384) & 6,000 & 0.292 & 0.493 & $+0.070$ & 0.967 & 0.984\\
SEAM 10 test traces & TTN 8q $L=4$ (440) & 6,000 & 0.319 & 0.614 & $+0.048$ & 0.948 & 0.974\\
SEAM 10 test traces & 1D CNN (10,921) & 6,000 & 0.203 & 0.291 & $-0.009$ & 0.988 & 0.994\\
SEAM full section & Initial $Z_{0}$ / Ridge & 300,600 & 1.20 / 0.93 & 1.86 / 1.51 & $-0.58$ / $-0.29$ & 0.533 / 0.694 & 0.763 / 0.840\\
SEAM full section & MLP (381) / CNN & 300,600 & 0.32 / 0.26 & 0.64 / 0.45 & $-0.11$ / $-0.04$ & 0.944 / 0.972 & 0.973 / 0.986\\
SEAM full section & QNN / TTN & 300,600 & 0.37 / 0.39 & 0.71 / 0.77 & $-0.01$ / $-0.03$ & 0.932 / 0.919 & 0.966 / 0.959\\
Teapot 62-TpX-10 (Blind 1) & Initial / Ridge (19) & 171 & 1.93 / 1.84 & 2.50 / 2.33 & $-1.35$ / $-1.03$ & 0.045 / 0.169 & 0.830 / 0.829\\
Teapot 62-TpX-10 (Blind 1) & MLP (121) / CNN & 171 & 1.92 / 1.87 & 2.44 / 2.38 & $-1.18$ / $-1.11$ & 0.089 / 0.133 & 0.670 / 0.814\\
Teapot 62-TpX-10 (Blind 1) & QNN (112) / TTN (136) & 171 & 1.74 / 1.82 & 2.23 / 2.26 & $-0.90$ / $-0.65$ & 0.239 / 0.215 & 0.746 / 0.651\\
Teapot 24-JX-34 (Blind 2) & Initial / Ridge / MLP & 81 & 0.82 / 0.96 / 1.12 & 1.32 / 1.36 / 1.49 & $+0.04$ / $+0.34$ / $+0.63$ & 0.066 / 0.009 / $-0.187$ & 0.57 / 0.57 / 0.20\\
Teapot 24-JX-34 (Blind 2) & CNN / QNN / TTN & 81 & 0.94 / 1.03 / 1.19 & 1.34 / 1.39 / 1.51 & $+0.32$ / $+0.40$ / $+0.66$ & 0.044 / $-0.027$ / $-0.211$ & 0.46 / 0.24 / 0.18\\
Teapot 14-LX-28-WD (Blind 3) & Initial / Ridge / MLP & 75 & 0.55 / 0.65 / 1.04 & 0.67 / 0.74 / 1.16 & $+0.03$ / $+0.32$ / $+0.90$ & $-0.004$ / $-0.242$ / $-2.047$ & $-0.03$ / $-0.04$ / $-0.03$\\
Teapot 14-LX-28-WD (Blind 3) & CNN / QNN / TTN & 75 & 0.66 / 0.87 / 1.06 & 0.76 / 0.97 / 1.22 & $+0.33$ / $+0.68$ / $+0.81$ & $-0.294$ / $-1.121$ / $-2.389$ & $-0.09$ / $+0.14$ / $-0.32$\\
Teapot 17-WX-21 (Valid) & Initial / Ridge / MLP & 283 & 1.61 / 1.53 / 1.66 & 2.23 / 2.10 / 2.18 & $-1.06$ / $-0.75$ / $-0.59$ & 0.066 / 0.177 / 0.109 & 0.78 / 0.78 / 0.49\\
Teapot 17-WX-21 (Valid) & CNN / QNN / TTN & 283 & 1.58 / 1.54 / 1.55 & 2.16 / 2.04 / 2.02 & $-0.83$ / $-0.41$ / $-0.30$ & 0.127 / 0.224 / 0.236 & 0.73 / 0.64 / 0.60\\
Teapot 56-TpX-10 (Train) & Initial / Ridge / MLP & 190 & 1.80 / 1.81 / 1.45 & 2.12 / 2.10 / 1.73 & $-0.23$ / $+0.11$ / $+0.32$ & 0.311 / 0.328 / 0.545 & 0.81 / 0.81 / 0.85\\
Teapot 56-TpX-10 (Train) & CNN / QNN / TTN & 190 & 1.77 / 1.69 / 1.77 & 2.07 / 1.99 / 2.08 & $+0.03$ / $+0.18$ / $+0.49$ & 0.348 / 0.396 / 0.342 & 0.83 / 0.83 / 0.74\\
\hline
\end{tabular}
}}
\end{table}

\clearpage
\section*{S5 Complete hardware-versus-simulator evaluation, readout mitigation, and SEAM ground-truth validation}

\begin{figure}[!htbp]
\centering
\includegraphics[width=\textwidth]{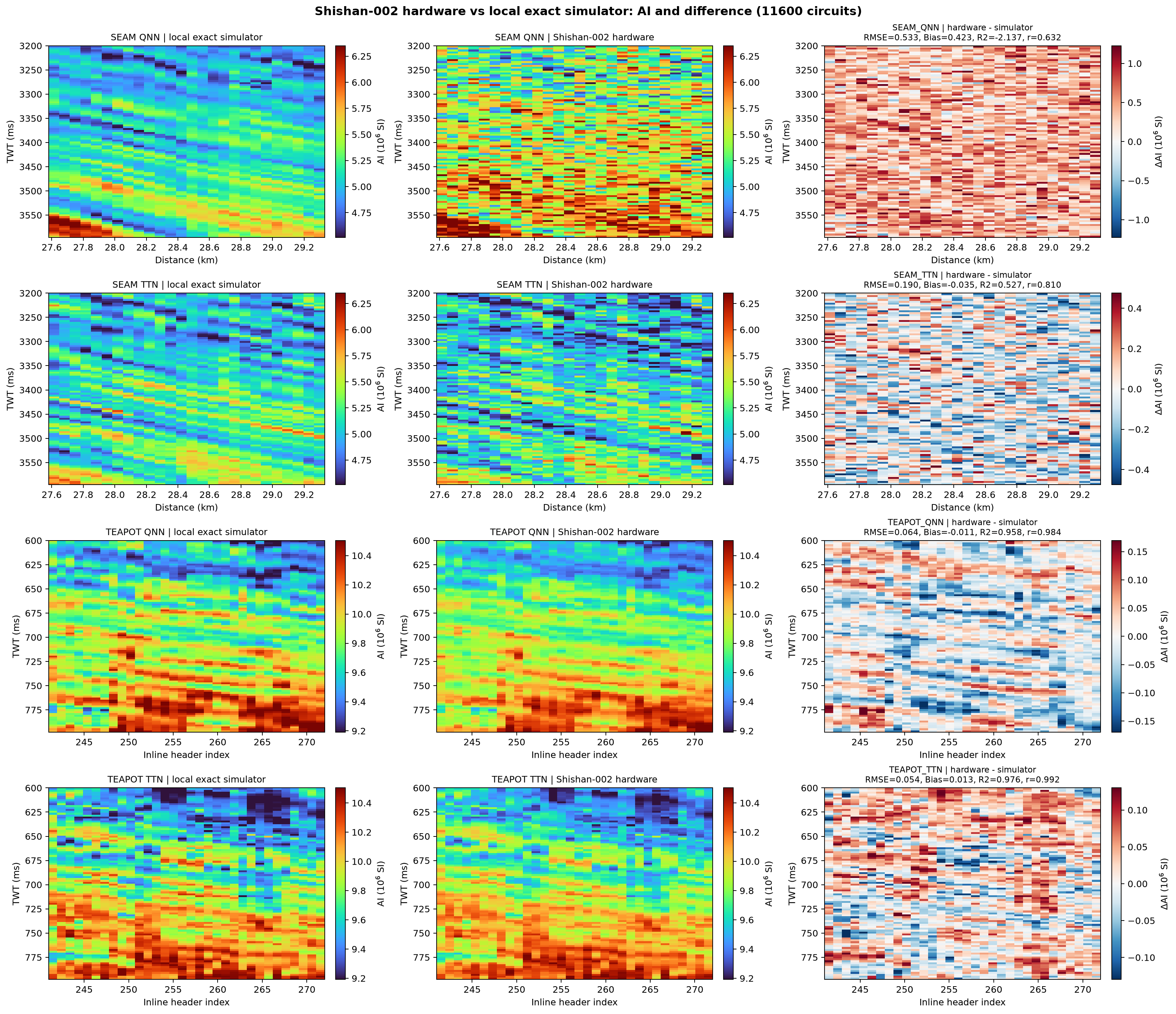}
\caption{Paired Shishan-002 raw hardware versus exact local state-vector simulator and difference maps across all 11,600 executed circuits (rows: SEAM QNN, SEAM TTN, Teapot Dome QNN, Teapot Dome TTN; columns: local exact simulator, Shishan-002 raw hardware at 1,024 shots/circuit, and hardware-minus-simulator difference $\Delta\mathrm{AI}$). All panels use the identical frozen checkpoints evaluated on Shishan-002 without simulator alignment or readout mitigation.}
\label{fig:S3}
\end{figure}

\begin{figure}[!htbp]
\centering
\includegraphics[width=\textwidth]{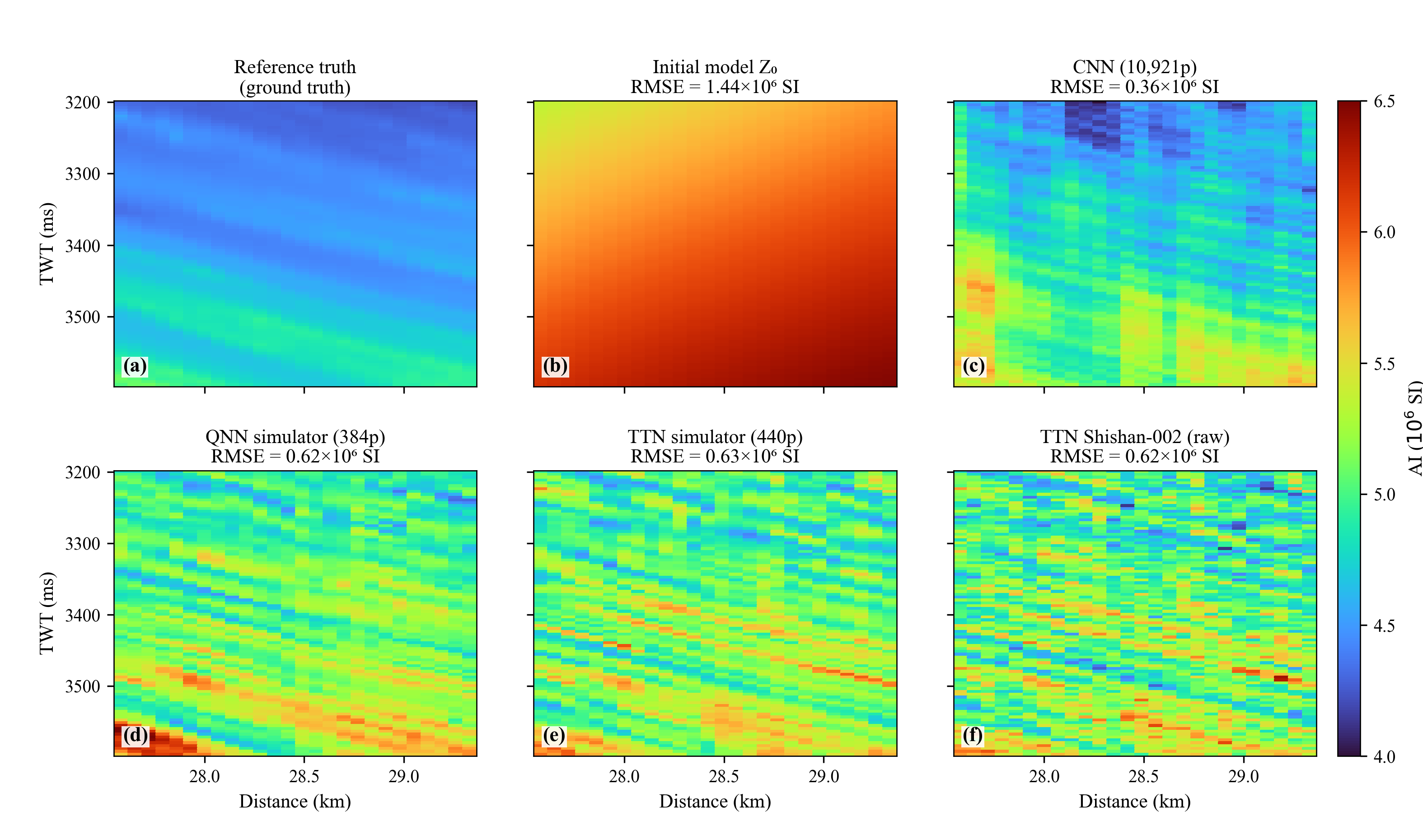}
\caption{SEAM cropped-window (27.58--29.33~km, 3200--3596~ms) ground-truth impedance validation: (a) reference ground truth; (b) RGT-constrained initial model $Z_{0}$ ($\mathrm{RMSE}=1.44\times10^{6}$~SI); (c) CNN ($0.36$); (d) QNN simulator ($0.62$); (e) TTN simulator ($0.63$); and (f) directly decoded Shishan-002 TTN hardware ($0.62\times10^{6}$~SI), demonstrating a 57.3\% ground-truth RMSE reduction relative to $Z_{0}$ executed directly on physical superconducting hardware.}
\label{fig:S4}
\end{figure}

Table~\ref{tab:S5} compiles hardware-versus-simulator consistency metrics for Tianyan-287 (512 shots/circuit; $\sim$80.6~min proportional runtime for 11,600 window circuits) and Shishan-002 (1,024 shots/circuit), including raw decoding, Tianyan-287 SEAM moment-aligned diagnostics (main-text Figure~2m, o), single-qubit readout error mitigation (REM; average $P(1|0)=0.0446$, $P(0|1)=0.0687$), 1,024-shot ideal-sampling baselines, three-run repeat-measurement standard deviations, and direct SEAM cropped-window ground-truth RMSE. Figure~\ref{fig:S3} shows paired Shishan-002 local-simulator, raw hardware, and difference maps across all 11,600 circuits. Figure~\ref{fig:S4} compares SEAM cropped-window ground truth, initial model $Z_{0}$ ($\mathrm{RMSE}=1.44\times10^{6}$~SI), CNN ($0.36$), QNN/TTN simulators ($0.62/0.63$), and directly decoded Shishan-002 TTN hardware ($0.62\times10^{6}$~SI---a 57.3\% RMSE reduction relative to $Z_{0}$ executed on physical superconducting hardware; deeper-routed Shishan-002 QNN hardware yields $1.07\times10^{6}$~SI, Table~\ref{tab:S5}).

\begin{table}[!htbp]
\centering
\caption{Complete hardware-versus-simulator consistency and SEAM window ground-truth metrics (AI units: $10^{6}\;\mathrm{kg\cdot m^{-2}\cdot s^{-1}}$).}
\label{tab:S5}
{\resizebox{\linewidth}{!}{%
\begin{tabular}{@{}llccccc@{}}
\hline
\textbf{Platform / Reference} & \textbf{Task ($N$)} & \textbf{RMSE} & \textbf{Bias} & \textbf{$R^{2}$} & \textbf{Pearson $r$} & \textbf{Shot RMSE / Repeat SD / Notes}\\
\hline
Tianyan-287 (512s, raw) & TEAPOT\_QNN (3,200) & 0.075 & $+0.006$ & 0.945 & 0.975 & vs.\ simulator\\
Tianyan-287 (512s, raw) & TEAPOT\_TTN (3,200) & 0.164 & $-0.036$ & 0.865 & 0.941 & vs.\ simulator\\
Tianyan-287 (512s, raw) & SEAM\_QNN (2,600) & 2.768 & $+2.600$ & $-83.66$ & 0.119 & vs.\ simulator ($\sim$81~min total)\\
Tianyan-287 (512s, raw) & SEAM\_TTN (2,600) & 1.792 & $+1.705$ & $-41.29$ & 0.284 & vs.\ simulator ($\sim$81~min total)\\
Tianyan-287 (aligned$^{*}$) & SEAM\_QNN (2,600) & 0.359 & $+0.001$ & $-0.425$ & 0.317 & Diagnostic Fig.~2m$^{*}$\\
Tianyan-287 (aligned$^{*}$) & SEAM\_TTN (2,600) & 0.379 & $+0.005$ & $-0.894$ & 0.316 & Diagnostic Fig.~2o$^{*}$\\
Shishan-002 (1024s, raw) & TEAPOT\_QNN (3,200) & 0.064 & $-0.011$ & 0.958 & 0.984 & 0.018 / 0.014\\
Shishan-002 (1024s, raw) & TEAPOT\_TTN (3,200) & 0.054 & $+0.013$ & 0.976 & 0.992 & 0.016 / 0.017\\
Shishan-002 (1024s, raw) & SEAM\_QNN (2,600) & 0.533 & $+0.423$ & $-2.137$ & 0.632 & 0.290 / 0.311\\
Shishan-002 (1024s, raw) & SEAM\_TTN (2,600) & 0.190 & $-0.035$ & 0.527 & 0.810 & 0.165 / 0.134\\
Shishan-002 (1024s, +REM) & TEAPOT\_QNN (3,200) & 0.028 & --- & 0.992 & 0.996 & Single-qubit REM\\
Shishan-002 (1024s, +REM) & TEAPOT\_TTN (3,200) & 0.025 & --- & 0.995 & 0.997 & Single-qubit REM\\
Shishan-002 (1024s, +REM) & SEAM\_QNN (2,600) & 0.427 & --- & $-1.016$ & 0.547 & Single-qubit REM\\
Shishan-002 (1024s, +REM) & SEAM\_TTN (2,600) & 0.199 & --- & 0.477 & 0.796 & Single-qubit REM\\
SEAM Window vs.\ Truth & Initial $Z_{0}$ (2,600) & 1.441 & $+1.431$ & --- & 0.745 & Baseline prior (Fig.~S4b)\\
SEAM Window vs.\ Truth & CNN / QNN / TTN sim & 0.36 / 0.62 / 0.63 & $+0.30$ / $+0.59$ / $+0.57$ & --- & 0.84 / 0.71 / 0.45 & Simulators (Fig.~S4c--e)\\
SEAM Window vs.\ Truth & Shishan-002 QNN raw & 1.070 & $+1.009$ & --- & 0.507 & $-25.7$\% RMSE vs.\ $Z_{0}$ (28 SWAP)\\
SEAM Window vs.\ Truth & Shishan-002 TTN raw & 0.616 & $+0.538$ & --- & 0.368 & $-57.3$\% RMSE vs.\ $Z_{0}$ (Fig.~S4f)\\
\hline
\end{tabular}
}}
\vspace{2pt}
\par\noindent\footnotesize $^{*}$Moment-aligned rows match standardized logarithmic residuals to simulator mean and variance purely for structural visualization in main-text Figure~2m, o; they are not an independent calibration.
\end{table}

\clearpage

\end{document}